\documentclass[sigconf]{acmart}

\renewcommand\footnotetextcopyrightpermission[1]{}
\usepackage{booktabs}
\usepackage{multirow}
\usepackage{colortbl}
\usepackage{graphicx}
\usepackage{placeins}
\usepackage{tikz}
\usetikzlibrary{positioning,arrows.meta,fit,backgrounds,calc}

\extrafloats{100}
\graphicspath{{figures/}}

\newcommand{\method}{\textsc{Wire}}

\acmConference[Under review for WWW '27]{Proceedings of the ACM Web Conference 2027}{May 10--14, 2027}{Dublin, Ireland}
\acmYear{2027}
\copyrightyear{2027}

\begin{document}

\title{WIRE: Enriching Knowledge-Aware Recommenders with an
Externally Sourced LLM Channel}

%

\author{Fatma Nur Dumlupınar Keşir}
\email{fatma.dumlupinar@std.bogazici.edu.tr}
\affiliation{%
  \department{Institute for Data Science and Artificial Intelligence}
  \institution{Bogazici University}
  \city{Istanbul}
  \country{Turkey}
}

\author{Mustafa Taha Koçyiğit}
\email{taha.kocyigit@bogazici.edu.tr}
\affiliation{%
  \department{Institute for Data Science and Artificial Intelligence}
  \institution{Bogazici University}
  \city{Istanbul}
  \country{Turkey}
}

\begin{abstract}
An LLM-derived channel is only as informative as the text it was built from.
In knowledge-aware recommendation that text is usually drawn from inside the
system: the item fields a dataset provides, or the triples of its own
knowledge graph. Such a channel adds no fact the system did not already hold, and
cannot be built at all where no graph exists.

\method{} (Web-sourced Item Representation Enrichment) assembles it from
outside instead. Each catalogue item is resolved against six public Web services across the three catalogues, and a vision--language model describes the item's cover or poster, so that the
channel carries content and imagery absent from the knowledge graph. It enters two GNN
backbones under one protocol, one knowl\-edge-aware and multi-view contrastive,
the other knowledge-graph-free, at a point of entry treated as a variable, and
every difference is judged against a noise floor measured per dataset.

Both backbones improve beyond a per-dataset noise floor on the two sparser
datasets, and within it on the densest; how much is available at all proves
to be governed by interaction density. Imagery carries signal on its own but
adds nothing once rich text is present. A cold-start gain, examined list by list, turns
out to be a population prior rather than personalisation.
\end{abstract}

\ccsdesc[500]{Information systems~Recommender systems}

\keywords{Recommender systems, Knowledge-aware recommendation, Knowledge
graphs, Large language models, Graph neural networks}

\maketitle

\definecolor{wireInk}{HTML}{20252B}
\definecolor{wireGray}{HTML}{69737D}
\definecolor{wireLine}{HTML}{D6DCE2}
\definecolor{wireBlue}{HTML}{0072B2}
\definecolor{wireBlueLight}{HTML}{E7F1F7}
\definecolor{wireOrange}{HTML}{D55E00}
\definecolor{wireOrangeLight}{HTML}{FBEFE6}
\definecolor{wireOrangeText}{HTML}{A64700}
\definecolor{wireFloor}{HTML}{E3E7EB}
\begin{figure*}[!t]
\centering
{\renewcommand{\sfdefault}{phv}%
\resizebox{\textwidth}{!}{\input{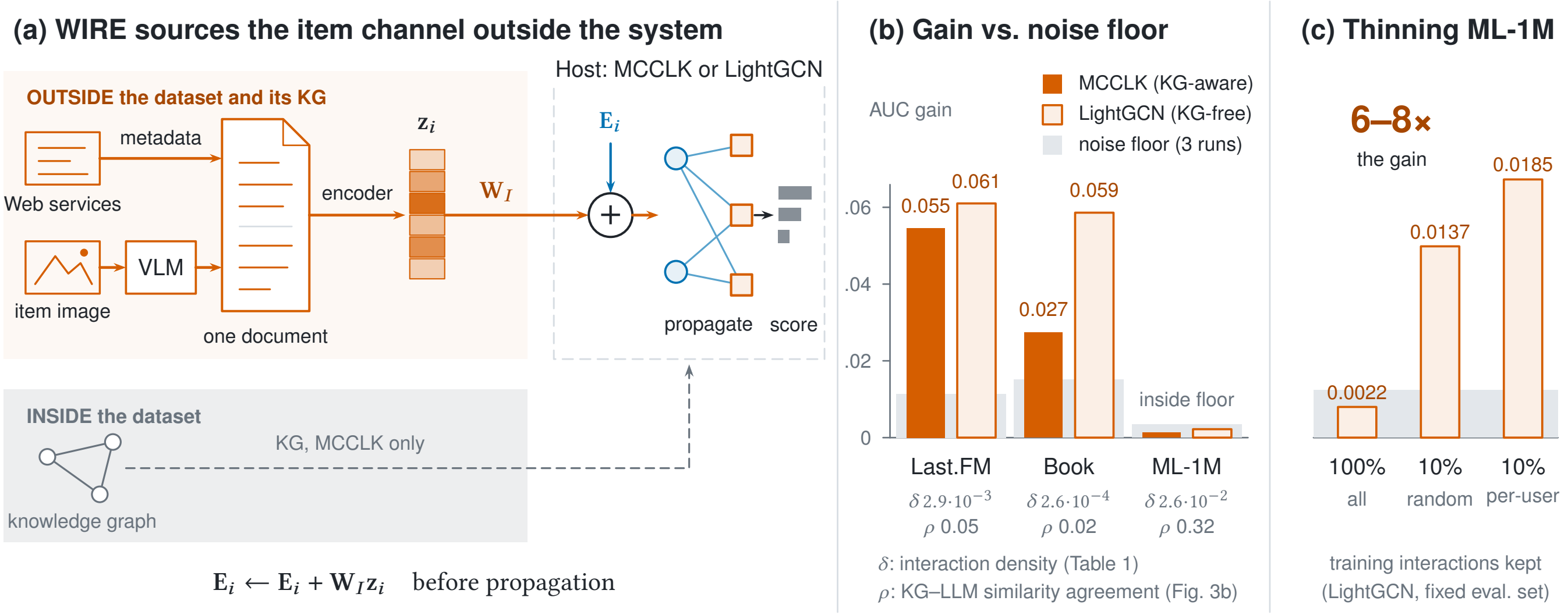}}}
\caption{\method{}, and where it pays off.
(a)~Each item is resolved against public Web services; its metadata and a
vision--language description of its image form one text document. Its
embedding $\mathbf{z}_i$ is projected and added to the host's item embedding
before propagation; the user side is analogous
(Sec.~\ref{sec:method:signals}). \method{} does not read the
knowledge graph, where prior LLM channels for these datasets read; the graph
enters only through the MCCLK host.
(b)~AUC gain of item-side \method{} over each backbone in a single run
(Table~\ref{tab:ablation-source}), against the per-dataset noise floor of
Sec.~\ref{sec:design:noise}; $\delta$ is interaction density, $\rho$ the
agreement between KG- and LLM-induced item similarities
(Sec.~\ref{sec:results:density}).
(c)~LightGCN's gain on MovieLens-1M when its training interactions are
thinned, on its own vertical scale.
Reading: the gain clears the floor on the two sparse datasets, where the
graph agrees least with the channel, and stays inside it on MovieLens-1M,
until that dataset is thinned.}
\Description{Three panels. Left: the WIRE pipeline. An upper region labelled
outside the dataset and its knowledge graph shows public Web metadata and an
item image described by a vision-language model combined into one document,
encoded into an item vector, projected and added to the host item embedding
before graph propagation and scoring. A lower region labelled inside the
dataset shows its knowledge graph; a dashed arrow shows the knowledge graph
reaching the host only for MCCLK. Middle: grouped bars of AUC
gain for MCCLK and LightGCN on Last.FM, Book-Crossing and MovieLens-1M, with a
grey band marking each dataset's noise floor. Last.FM gains 0.055 and 0.061
against a floor of 0.0114; Book-Crossing gains 0.027 and 0.059 against a floor
of 0.0151; MovieLens-1M gains 0.0013 and 0.0022, inside its floor of 0.0034.
Interaction density and KG-LLM agreement are listed under each dataset. Right,
on its own scale: the LightGCN gain on MovieLens-1M is 0.0022 with all
training interactions, 0.0137 keeping ten percent uniformly at random, and
0.0185 keeping ten percent per user.}
\label{fig:overview}
\end{figure*}

\section{Introduction}
\label{sec:intro}

Large language model embeddings are now commonly added to recommender systems
as an auxiliary signal~\cite{rlmrec,ctrl,llmrec,kar,llmknowrec}. These papers
differ in how the embedding enters the model, but much less in what the
language model is given to read. LLMKnowRec~\cite{llmknowrec}
builds item text from the entity attributes of the dataset's knowledge graph,
which on Last.FM, by its authors' account, amount to song titles and artist
IDs.
CoLaKG~\cite{colakg} reads the knowledge graph's own triples, so its input
covers only what the graph holds and is unavailable where there is no graph.
In both cases the channel inherits the coverage of facts the system already
held, and is text only.

The signal does not exist in
these datasets. It was assembled by resolving each catalogue item against the
public Web services for its domain, six in all, and combining what they returned, imagery included, into
one document per item. This is what a platform does when it enriches a
catalogue; coverage and entity resolution are reported in
Sec.~\ref{sec:design:data}. Whether an external signal is worth sourcing is
the question this paper answers.

The channel goes to two hosts under one protocol. The first is
knowledge-aware and multi-view contrastive~\cite{mcclk}; the literature on
this family studies how redundant its channels are~\cite{kgtrimmer,simkgcl}
without ever supplying one from outside. The second host,
LightGCN~\cite{lightgcn}, uses no knowledge graph.

The approach is called \method{}, for Web-sourced Item Representation
Enrichment (Fig.~\ref{fig:overview}). Its contribution lies in what the channel carries rather than in
how it enters the model: the injection itself is plain additive fusion, while
the channel is assembled from outside both the dataset and its knowledge
graph. Evaluation covers three datasets, with every difference judged
against a per-dataset noise floor. Our contributions:

\begin{enumerate}
\item \textbf{An LLM channel sourced from outside the dataset and its
knowledge graph}
(Sec.~\ref{sec:design:data}). Six public Web services across three catalogues, with the poster or
cover described by a vision--language model and embedded with the text, so the
channel carries content absent from the knowledge graph, and can be built
where there is no knowledge graph. Its item similarities barely agree with
those the knowledge graph induces on Book-Crossing and Last.FM (Spearman
$\rho=0.02$ and $0.05$, against $0.32$ on MovieLens-1M), the datasets where it
gains most (Sec.~\ref{sec:results:density}); given to MCCLK it yields the best
AUC and F1 in our comparison (Table~\ref{tab:mcclk-comparison}).

\item \textbf{Interaction density governs how much gain is available} (Sec.~\ref{sec:results:headroom}). On the densest dataset no
injection clears the floor and removing the knowledge graph costs nothing; on
the two sparser datasets the gain is large, and thinning MovieLens-1M's
training interactions to $10\%$ makes it six to eight times larger on LightGCN
(Sec.~\ref{sec:results:density}).

\item \textbf{Rich text makes imagery redundant}
(Sec.~\ref{sec:results:ablation}). A document holding only the image
description beats the baseline by up to $+0.0378$ AUC, yet adding it to the
text changes AUC by at most $0.0044$, inside the noise floor in all six
cells: where descriptive metadata exists, the vision--language step can be
omitted.

\item \textbf{The knowledge graph, embedded as text, helps only the backbone
without it} (Sec.~\ref{sec:results:kgtext}). A document built from an item's own
knowledge-graph facts adds $+0.0418$ AUC on LightGCN/book against $+0.0011$ on
MCCLK, so on MCCLK nearly all of what the external document contributes is
content the graph does not already hold.

\item \textbf{The cold-start gain is a population prior, not personalisation}
(Sec.~\ref{sec:results:coldstart}). Cold-start users receive almost one shared
list: with user-side injection, $173$ of them see only $15$ distinct items
across all their top-$10$ lists, against $325$ at baseline, and a
non-personalised most-popular list scores above every configuration.
\end{enumerate}

\section{Related Work}
\label{sec:related}

\subsection{Knowledge-aware and multi-view contrastive recommendation}
\label{sec:related:kg}

Knowledge-graph-augmented collaborative filtering moved from fixed KG
embeddings~\cite{cke} and path propagation~\cite{ripplenet} to learning over
the graph directly~\cite{kgat,kgin}. One observation frames our results: CKAN~\cite{ckan} argues that the interaction and
KG signals should stay in \emph{separate} channels, and reports that the KG
channel's benefit nearly vanishes on a dense dataset. CKAN reports this
qualitatively and for the KG channel only; this paper confirms it
quantitatively, for a channel supplied from
outside (Sec.~\ref{sec:results:headroom}).

A second line makes the representation plural by contrasting perturbed or
unaugmented views~\cite{sgl,kgcl,simgcl,xsimgcl}; MCCLK~\cite{mcclk}, our
backbone, builds three separately named channels and contrasts them against
one another. A related group asks how much of a KG is redundant at all: KGTrimmer~\cite{kgtrimmer} removes up to $90\%$ of one without loss, and others
learn what to discount~\cite{diffkg,kgrec} or name MCCLK as a case of
insufficient view overlap~\cite{simkgcl}. No work in this
family supplies a channel from outside those two graphs; even the LLM channel
of DCGL (Sec.~\ref{sec:related:llm}) is written from the graph's own entities.

\subsection{Injecting LLM-derived signal into recommenders}
\label{sec:related:llm}

A recent line treats an LLM as a source of auxiliary representations. Some
works attach the embedding to the training objective only: RLMRec~\cite{rlmrec}
aligns profiles written from the reviews its datasets provide with the
backbone's output, and CTRL~\cite{ctrl} aligns text against tabular data.
Others enter it into the representation: LLMRec~\cite{llmrec} adds encoded item
and user features to the ID embeddings, KAR~\cite{kar} feeds LLM-generated item
facts and preference reasoning to CTR models as extra input fields, and
ONCE~\cite{once} replaces the content encoder. LLMKnowRec~\cite{llmknowrec} is
closest in task and architecture: it gates LLM embeddings into a KGIN-derived
encoder at three points and ablates them independently. CoLaKG~\cite{colakg}
has an LLM read item-centred KG subgraphs, mean-pools the result with the ID
embeddings before propagation, and builds an item--item graph from the same
embeddings; its hosts are not contrastive. DCGL~\cite{dcgl} is contrastive,
building separate ID and LLM channels over the knowledge graph, but its LLM
reads each entity's structured fields and describes every knowledge-graph
entity ($182{,}011$ on MovieLens-1M against our $2{,}445$ items), so it cannot
receive our item-level channel and is not run as a baseline.

Two gaps follow. \textbf{The injected signal is almost always derived from
data the recommender already holds}; where fields are incomplete the usual
remedy is to let the model supply the rest from its parameters~\cite{llmrec,kar},
which cannot be audited; none of LLMKnowRec, CoLaKG and DCGL uses imagery.
Importing outside knowledge has precedent in Linked Open Data
recommenders~\cite{figueroa2015slr,dinoia2012lod,ostuni2013topn,zhao2019kb4rec},
and imagery has long served as item content (Sec.~\ref{sec:related:mm}); what
is distinctive here is its place in LLM-enhanced knowledge-aware
recommendation, where the injected text is otherwise drawn from the dataset's
own fields or graph. \textbf{And the sparsest users are rarely evaluated}: DCGL,
for instance, removes users with fewer than five or ten interactions before
training.

\subsection{Scope: multimodally sourced, textually represented signal}
\label{sec:related:mm}

Our embeddings are assembled partly from item imagery, so a parallel
literature is adjacent. One school makes vision a channel in its own
right~\cite{vbpr,mmgcn,grcn,lattice,freedom,mgcn,lgmrec}. Another reduces
imagery to language before it reaches the
recommender~\cite{recgpt4v,mllmmsr,xreflect}. Ours belongs to the second: a
vision--language model describes each item's image, embedded alongside
metadata as one text document (Sec.~\ref{sec:design:data}). The
signal is multimodally \emph{sourced} but textually \emph{represented}, and is
treated as a single injected text embedding.

\section{Method}
\label{sec:method}

\subsection{The backbone, and where a signal can enter it}
\label{sec:method:loci}

Let $n$ users and $m$ items share one embedding table
$\mathbf{E}\in\mathbb{R}^{(n+m)\times d}$. The backbone~\cite{mcclk} derives
three item representations from this table. The \emph{structural} view
$\mathbf{e}^{S}_i$ comes from path-aware propagation over the
user--item--entity graph. The \emph{semantic} view $\mathbf{e}^{M}_i$ comes
from relation-aware propagation over the item--entity graph, which yields an
item--item graph $\mathbf{A}$ of the top-$k$ cosine neighbours of each item,
over which item features are then propagated. The \emph{collaborative} view
$\mathbf{e}^{C}_i$ comes from LightGCN~\cite{lightgcn} on the user--item graph
alone. The three are concatenated at scoring time. Users have only two views,
and the third slot is filled by duplicating the collaborative one:
\begin{equation}
\mathbf{e}_u = [\,\mathbf{e}^{S}_u \,\|\, \mathbf{e}^{C}_u \,\|\,
\mathbf{e}^{C}_u\,], \qquad
\mathbf{e}_i = [\,\mathbf{e}^{S}_i \,\|\, \mathbf{e}^{M}_i \,\|\,
\mathbf{e}^{C}_i\,].
\label{eq:concat}
\end{equation}
Three contrastive terms supervise these views. One pairs the two item views
that are built by propagation, $\ell(\mathbf{e}^{M}_i,\mathbf{e}^{C}_i)$. The
other two pair the collaborative view against the raw table row, for the item
and for the user: $\ell(\mathbf{E}_i,\mathbf{e}^{C}_i)$ and
$\ell(\mathbf{E}_u,\mathbf{e}^{C}_u)$.

Two properties of this backbone decide what an injection does. First,
$\mathbf{A}$ is recomputed from the embeddings themselves, so anything written
into $\mathbf{E}$ before propagation changes which items are neighbours and
not only what their features are. Second, two of the three contrastive terms
are anchored on raw table rows, so the same write also moves the targets the
self-supervised objective is trained against. An injection before propagation
therefore reaches all three views, the topology of one of them and two of the
three anchors at once; an injection after propagation reaches one view and no
part of the objective. The entry point is varied rather than fixed for that
reason.

\subsection{The injected signals}
\label{sec:method:signals}

Items carry an LLM embedding $\mathbf{z}_i\in\mathbb{R}^{d_L}$, built from the
external document described in Sec.~\ref{sec:design:data}, and a learned map
$\mathbf{W}_I$ brings it into the backbone's space. Users have no text of
their own in these datasets, so a profile is built from the items they
consumed:
\begin{equation}
\mathbf{p}_u = \frac{1}{|\mathcal{P}^{\text{tr}}_u|}
\sum_{i\in\mathcal{P}^{\text{tr}}_u}\mathbf{z}_i ,
\qquad
\mathbf{p}_u \leftarrow \mathbf{p}_u/\|\mathbf{p}_u\|_2 ,
\label{eq:profile}
\end{equation}
where $\mathcal{P}^{\text{tr}}_u$ are the user's \emph{training} positives
only, and users with none receive the global mean profile. The profile is
assembled after the split and the evaluation fold is never passed to the
routine, so it cannot leak, and it needs no further language-model calls. A
second learned map $\mathbf{W}_U$ projects it.

\subsection{Injecting the signal}
\label{sec:method:modes}

\method{} injects the projected embedding at one of two points,
independently on the item and the user side. Write
$\tilde{\mathbf{z}}_i = \mathbf{W}_I\mathbf{z}_i$ and
$\tilde{\mathbf{p}}_u = \mathbf{W}_U\mathbf{p}_u$. The main experiments use
\texttt{fusion\_train}, which adds the projection to the table row before
propagation:
\begin{equation}
\mathbf{E}_i \leftarrow \mathbf{E}_i + \tilde{\mathbf{z}}_i ,
\qquad
\mathbf{E}_u \leftarrow \mathbf{E}_u + \tilde{\mathbf{p}}_u .
\label{eq:fusiontrain}
\end{equation}
\texttt{fusion\_post} instead fuses after propagation, reaching the structural
view alone (Appendix~\ref{app:mechanisms}). On LightGCN, which has a single
table, Eq.~\eqref{eq:fusiontrain} applies to that table and
\texttt{fusion\_post} fuses after its propagation. Additive fusion before
propagation is standard~\cite{llmknowrec,colakg}. A variant that scales the user-side injection by how little the model has learned about each user is described in Appendix~\ref{app:mechanisms}.

\section{Experimental Setup}

\begin{table}[!t]
\caption{Dataset and structural statistics, ordered by interaction density. Interactions are positives; each is paired with one sampled negative during training and evaluation. Cold-start percentages are with respect to training positives. Reading: density falls by two orders of magnitude from Movie to Book; Movie's and Book's graphs are mostly background edges, Music's holds only item-headed triples; only Book has a sizeable cold-start population.}
\label{tab:datasets}
\centering
\footnotesize
\begin{tabular}{@{}lrrr@{}}
\toprule
& \textbf{Movie} & \textbf{Music} & \textbf{Book} \\
\midrule
Users & 6{,}036 & 1{,}872 & 17{,}860 \\
Items & 2{,}445 & 3{,}846 & 14{,}967 \\
Interactions (positives) & 376{,}886 & 21{,}173 & 69{,}873 \\
Interaction density & $2.6\times10^{-2}$ & $2.9\times10^{-3}$ & $2.6\times10^{-4}$ \\
KG triples & 1{,}241{,}995 & 15{,}518 & 151{,}500 \\
\midrule
Item-headed triples & 20{,}782 (1.67\%) & 15{,}518 (100\%) & 19{,}876 (13.12\%) \\
Background (entity--entity) & 1{,}221{,}213 & 0 & 131{,}624 \\
Median triples per item & 8 & 1 & 1 \\
Avg.\ positives per user & 62.4 & 11.3 & 3.9 \\
Cold-start users & 0.02\% & 0.16\% & 13.40\% \\
\bottomrule
\end{tabular}
\end{table}

%
%
\begin{table*}[!t]
\centering
\caption{AUC and F1 for CTR prediction. Unmarked rows are Table~2 of
MCCLK~\cite{mcclk} as published; shaded rows are our
runs (Sec.~\ref{sec:design:backbones}). \emph{Type}: CF, collaborative filtering; Emb., embedding-based; Path, path-based; GNN, GNN-based, the groups of~\cite{mcclk}; LLM, LLM-enhanced baselines. \textbf{Bold}: \method{} above its own backbone by more than the noise floor (Sec.~\ref{sec:design:noise}). Best per column underlined; $^{*}$ marks a best value ahead of the runner-up by more than that floor. Reading: \method{} on MCCLK is best on Book-Crossing and Last.FM, ahead of the runner-up by more than the floor on AUC; on Last.FM even \method{} on LightGCN ($0.9010$) exceeds MCCLK as published ($0.8763$). On MovieLens-1M, \method{} and the LLM-enhanced baselines lie within a few thousandths of their backbones.}
\label{tab:mcclk-comparison}
\begin{tabular}{llcccccc}
\toprule
\multirow{2}{*}{Type} & \multirow{2}{*}{Model} & \multicolumn{2}{c}{Book-Crossing} &
\multicolumn{2}{c}{MovieLens-1M} & \multicolumn{2}{c}{Last.FM} \\
\cmidrule(lr){3-4}\cmidrule(lr){5-6}\cmidrule(lr){7-8}
 & & AUC & F1 & AUC & F1 & AUC & F1 \\
\midrule
\emph{CF} & BPRMF~\cite{bpr}      & 0.6583 & 0.6117 & 0.8920 & 0.7921 & 0.7563 & 0.7010 \\
\rowcolor{gray!20}\cellcolor{white} & LightGCN~\cite{lightgcn} & 0.7015 & 0.6422 & 0.9392 & 0.8650 & 0.8400 & 0.7527 \\
\midrule
\emph{Emb.} & CKE~\cite{cke}        & 0.6759 & 0.6235 & 0.9065 & 0.8024 & 0.7471 & 0.6740 \\
 & RippleNet~\cite{ripplenet} & 0.7211 & 0.6472 & 0.9190 & 0.8422 & 0.7762 & 0.7025 \\
\midrule
\emph{Path} & PER~\cite{per}       & 0.6048 & 0.5726 & 0.7124 & 0.6670 & 0.6414 & 0.6033 \\
\midrule
\emph{GNN} & KGCN~\cite{kgcn}     & 0.6841 & 0.6313 & 0.9090 & 0.8366 & 0.8027 & 0.7086 \\
 & KGNN-LS~\cite{kgnnls} & 0.6762 & 0.6314 & 0.9140 & 0.8410 & 0.8052 & 0.7224 \\
 & KGAT~\cite{kgat}      & 0.7314 & 0.6544 & 0.9140 & 0.8440 & 0.8293 & 0.7424 \\
 & KGIN~\cite{kgin}      & 0.7273 & 0.6614 & 0.9190 & 0.8441 & 0.8486 & 0.7602 \\
 & MCCLK~\cite{mcclk}    & 0.7625 & 0.6777 & 0.9351 & 0.8631 & 0.8763 & 0.8008 \\
\rowcolor{gray!20}\cellcolor{white} & MCCLK       & 0.7673 & 0.6835 & 0.9373 & 0.8650 & 0.8655 & 0.7849 \\
\midrule
\rowcolor{gray!20}\cellcolor{white}\emph{LLM} & RLMRec-Con~\cite{rlmrec} (LightGCN) & 0.7246 & 0.6644 & \underline{0.9430} & 0.8684 & 0.8874 & 0.7845 \\
\rowcolor{gray!20}\cellcolor{white} & RLMRec-Gen~\cite{rlmrec} (LightGCN) & 0.7128 & 0.6498 & 0.9395 & \underline{0.8745} & 0.8481 & 0.7597 \\
\rowcolor{gray!20}\cellcolor{white} & RLMRec-Con~\cite{rlmrec} (MCCLK)    & 0.7660 & 0.6854 & 0.9389 & 0.8682 & 0.8774 & 0.7966 \\
\rowcolor{gray!20}\cellcolor{white} & RLMRec-Gen~\cite{rlmrec} (MCCLK)    & 0.7746 & 0.6924 & 0.9385 & 0.8659 & 0.8779 & 0.7938 \\
\rowcolor{gray!20}\cellcolor{white} & CoLaKG~\cite{colakg}              & 0.7759 & 0.6841 & 0.9414 & 0.8715 & 0.9039 & 0.8051 \\
\midrule
\rowcolor{gray!20}\cellcolor{white}\emph{Ours} & \textbf{\method{} (LightGCN)} & \textbf{0.7601} & \textbf{0.6902} & 0.9414 & 0.8717 & \textbf{0.9010} & \textbf{0.8174} \\
\rowcolor{gray!20}\cellcolor{white} & \textbf{\method{} (MCCLK)}    & \textbf{\underline{0.7947}}$^{*}$ & \textbf{\underline{0.7023}} & 0.9386 & 0.8656 & \textbf{\underline{0.9201}}$^{*}$ & \textbf{\underline{0.8404}}$^{*}$ \\
\bottomrule
\end{tabular}
\end{table*}

\subsection{Datasets}
\label{sec:design:data}

The three datasets of the original paper are used: MovieLens-1M~\cite{movielens}
(in the RippleNet/KGCN preprocessing lineage), Last.FM from
HetRec~2011~\cite{hetrec}, and Book-Crossing~\cite{bookcrossing}, referred to below as Movie, Music and Book.

Table~\ref{tab:datasets} reports the standard statistics together with the
structural ones our analysis depends on. The row that matters most for this
paper is \emph{interaction density}, which differs widely across the three
datasets; Sec.~\ref{sec:results:headroom} argues that this
is what governs how much an injected channel can contribute. Two structural
rows support that argument. \emph{Item-headed triples} is the share of the
knowledge graph whose head is a catalogue item rather than a background
entity. It is not a coverage measure, because every item in all three datasets
has at least one triple. Its complement is the \emph{background} subgraph of
entity-to-entity edges, which is the structure through which a graph encoder
can enrich an item indirectly, and it ranges from $1.22$M edges on movie to
none at all on music. Interactions are
counted as positives. Following the protocol of the original paper, training
and evaluation pair each positive with one uniformly sampled unobserved
item.
Table~1 of~\cite{mcclk} reports the resulting labelled-pair count rather than
the positives, which is why its interaction figures are exactly twice ours on
all three datasets.

In the knowledge-graph preprocessing used here, none of the three datasets
provides item content,
so it was assembled from each item's identifier: films
against TMDB (title, genres, tagline, overview, keywords, release date,
average user rating, poster), books against the Google Books API and Open
Library by ISBN (title, authors, publication year and publisher, categories,
description, cover), and musicians against Last.fm, MusicBrainz and Deezer by
name (tags, biography, facts such as origin and years active, artist image). Resolution is imperfect
and is recorded. Usable imagery covers $99.0\%$ of movie items, $95.2\%$
of music and $94.0\%$ of book.

Item embeddings are $4096$-dimensional and built the same way for all three
datasets. Per item, one plain-text document of labelled fields (\texttt{Title:},
\texttt{Genres:}, \ldots) combines the metadata above with a description of the item's poster, photograph or cover written by a
vision--language model (\texttt{gemini-2.5-flash}~\cite{gemini25}; prompts in
Appendix~\ref{app:prompts}), and that document is
embedded with a text embedding model (\texttt{Qwen3-Embedding-8B}~\cite{qwen3emb}); the
resulting vectors are L2-normalised. The
imagery therefore never enters as a visual feature vector; it is turned into
text first. Items whose image was missing or unusable contribute no visual
line: $25$ films, $183$ artists and $902$ books. The result is treated
throughout as a single injected text embedding, with index alignment verified
against the source records.

\begin{figure*}[!t]
\centering
\includegraphics[width=\textwidth]{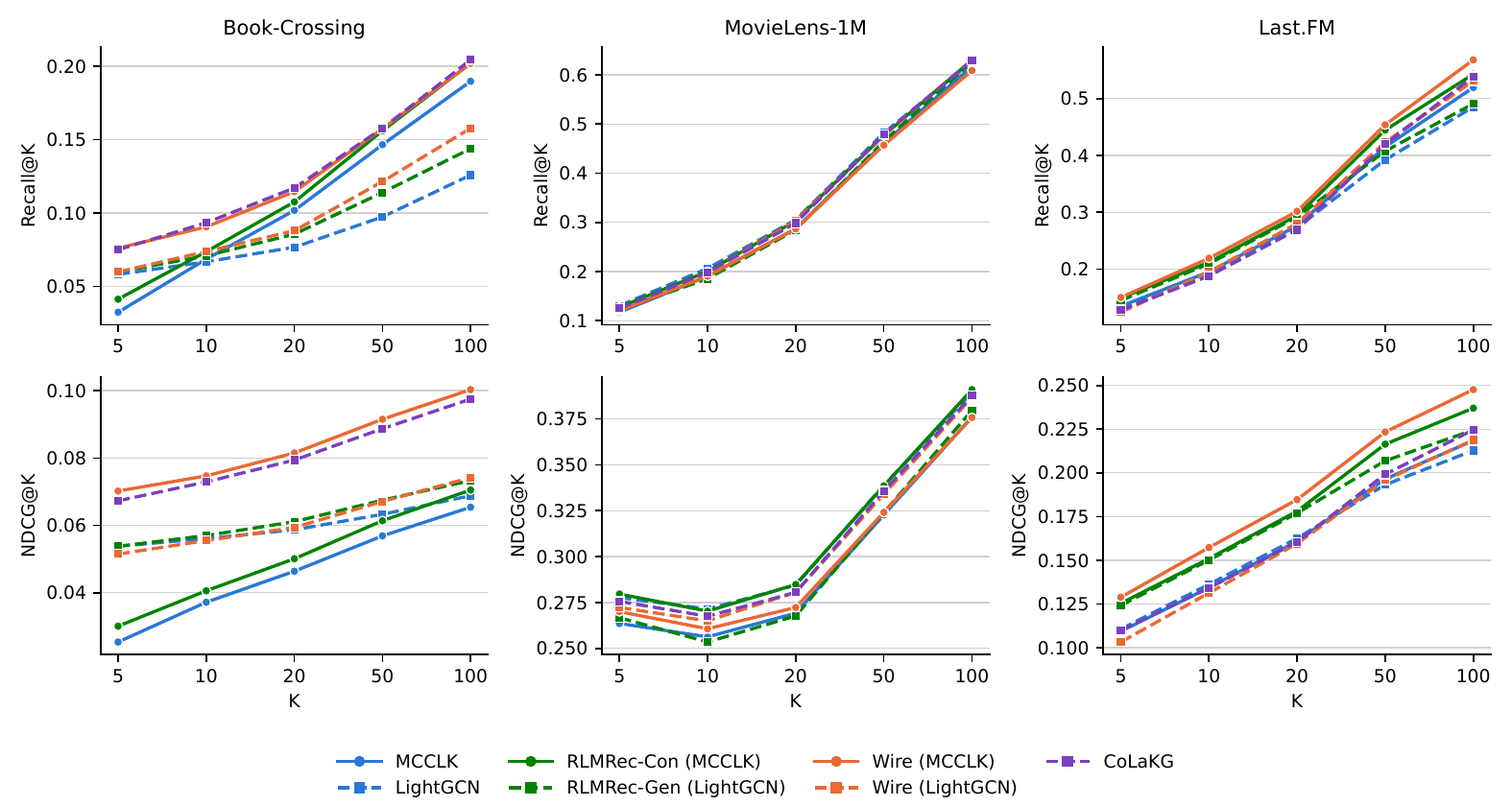}
\caption{Recall@$K$ (top) and NDCG@$K$ (bottom) for $K\in\{5,10,20,50,100\}$
over all test users and items, training positives masked. Colour marks the
method; solid lines with circles are MCCLK-based and dashed lines with squares
LightGCN-based, CoLaKG included. Reading: on Last.FM, \method{} on MCCLK is the highest curve at every cutoff in both metrics; on Book-Crossing it leads in NDCG and shares the top of Recall with CoLaKG; on MovieLens-1M the curves are nearly indistinguishable.}
\label{fig:topk}
\end{figure*}


\subsection{Backbones}
\label{sec:design:backbones}

The channel enters two hosts: MCCLK~\cite{mcclk}
(Sec.~\ref{sec:method:loci}) and LightGCN~\cite{lightgcn}, a purely
collaborative encoder with no knowledge graph and no contrastive objective.
Because the two differ in both respects, a difference between them is not
attributed to the knowledge graph alone. To isolate the graph, MCCLK is also
run with its \emph{background subgraph} removed: the $1{,}221{,}213$
entity-to-entity edges among movie's $1{,}241{,}995$ triples, keeping every
item-headed triple and leaving the objective, the semantic view and the
entity indexing unchanged (Sec.~\ref{sec:results:headroom}).

Two LLM-enhanced methods are run for comparison. RLMRec~\cite{rlmrec} is
model-agnostic by its authors' account and is attached to both backbones;
CoLaKG~\cite{colakg} is run on LightGCN, as its authors define it. Both
receive \method{}'s embedding in place of their own LLM-written text, so they
differ from \method{} only in how the signal enters. Each is integrated
through the mechanism of its released code, an alignment loss on the final
embedding for RLMRec and an adapter with fusion before propagation for CoLaKG.

\subsection{Protocol}
\label{sec:design:protocol}

We follow the data pipeline and evaluation protocol of the backbone's
released code~\cite{mcclk}, including its random split of the interactions,
fixed across all runs. The split is row-level rather than user-level or
temporal, because the interaction files carry no timestamps, so a user's
interactions can fall on both sides. Every comparison in this paper is between configurations that
share that identical fold.

Each positive is paired with one uniformly sampled unobserved item. AUC and F1
are computed over the labelled evaluation pairs. Recall@$K$ and NDCG@$K$ in
Figure~\ref{fig:topk} are computed over all
test users and all items, with training positives masked; the cold-start
analysis instead samples $500$ users on book and $300$ on movie and music,
among those with at least one training row (a positive or a sampled negative)
and one evaluation positive.
Hyperparameters follow the backbone's released settings and are listed in
Appendix~\ref{app:hparams}.

\subsection{What counts as a difference}
\label{sec:design:noise}

Several of the effects reported here are small, so we first measured how much AUC moves when only the random seed changes. The uninjected baseline and
item-side and user-side fusion were repeated three times with different
random initialisation, on all six dataset\,$\times$\,backbone cells. The resulting AUC spreads differ by
an order of magnitude between datasets. The largest spread is $0.0034$ on
movie, $0.0114$ on music and $0.0151$ on book, and the median spread is
$0.0012$, $0.0076$ and $0.0054$ respectively. The largest spread is taken as
the floor for each dataset, and differences below it are treated as not
distinguishable. Music's floor is three times what movie would have suggested,
which is why each dataset was measured rather than one number assumed.

\section{Results}
\label{sec:results}
The external channel enters two GNN-based recommenders, the knowledge-aware
MCCLK and the purely collaborative LightGCN, on three datasets, with
everything else held fixed
(Sec.~\ref{sec:design:protocol}). It helps: the full sweep
(Table~\ref{tab:main}, Appendix~\ref{app:full-sweep}) shows a positive and
often large effect from at least one configuration in every
dataset$\times$backbone cell except movie, where the collaborative signal is
already dense enough to leave little room for any auxiliary channel
(Sec.~\ref{sec:results:headroom}). Where the gain comes from is not fixed, and
that dependence decides how the channel should be deployed.

Table~\ref{tab:mcclk-comparison} places the result in MCCLK's own comparison,
extended with a KG-free backbone, RLMRec~\cite{rlmrec}, CoLaKG~\cite{colakg}
and \method{} on both backbones. RLMRec and CoLaKG receive the same embedding
as \method{} (Sec.~\ref{sec:design:backbones}), so differences among them lie
in how the signal enters, not in the signal. On Book-Crossing and Last.FM,
\method{} on MCCLK is ahead of the strongest of them, CoLaKG, by more than the
floor ($0.7947$ against $0.7759$ AUC, and $0.9201$ against $0.9039$). On
LightGCN the order reverses: CoLaKG is ahead of \method{} ($0.7759$ against
$0.7601$ on Book-Crossing), its item--item graph adding what plain fusion does
not. The advantage of \method{} therefore comes from the multi-view host, where
fusion before propagation reaches every view and the semantic graph
(Sec.~\ref{sec:method:loci}). On MovieLens-1M every method stays close to its
backbone, as Sec.~\ref{sec:results:headroom} explains.

Figure~\ref{fig:topk} gives seven of these models as ranking metrics over all
test users and items, with training positives masked; the ordering largely
follows the AUC table. CoLaKG shares the top of Recall on Book-Crossing despite
lower AUC and F1: its retrieval-augmented item graph gives LightGCN the
item--item structure that MCCLK's semantic view already supplies.

\begin{figure*}[!t]
\centering
\includegraphics[width=0.82\textwidth]{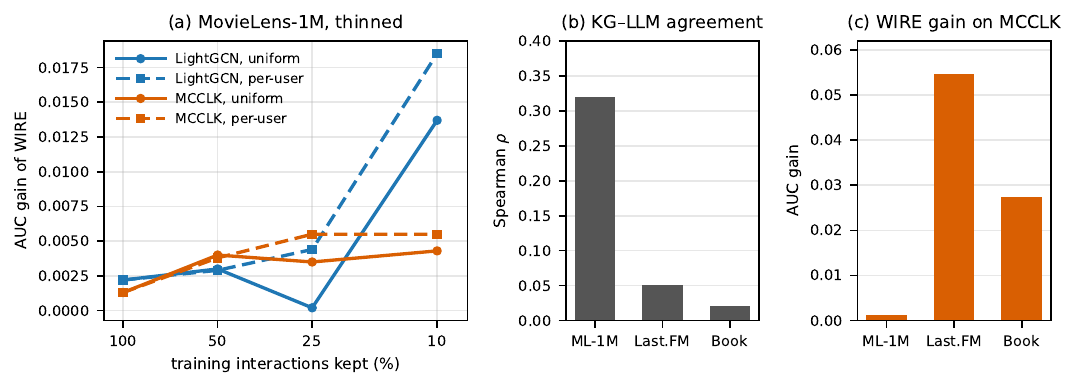}
\caption{(a)~AUC gain of \method{} over its baseline on MovieLens-1M as
training interactions are removed (solid: uniform; dashed: per user).
(b)~Spearman $\rho$ between the item similarities induced by the knowledge
graph's item-level triples and by the LLM embedding ($2{,}000$ items per
dataset). (c)~Gain of \method{} on MCCLK on the full data. Reading: on LightGCN the gain of \method{} grows as the data thins ($+0.0022$ on the full data to $+0.0137$ and $+0.0185$ at $10\%$), on MCCLK it stays between $+0.0035$ and $+0.0055$; graph--LLM agreement is high only on MovieLens-1M ($\rho=0.32$), where the gain on MCCLK is smallest.}
\label{fig:density}
\end{figure*}

\subsection{How much there is to gain}
\label{sec:results:headroom}

\begin{table}[!t]
\caption{What removing the knowledge graph costs, against interaction
density. \emph{Pos./user}: mean positives per user; \emph{Cost}: AUC of the
KG-aware backbone minus that of the KG-free one. Movie's cost lies inside its
floor of $0.0034$. Reading: the cost of removing the graph rises as density falls, from nothing on Movie to $+0.0255$ on Music and $+0.0658$ on Book.}
\label{tab:headroom}
\centering
\small
\begin{tabular}{@{}l r r r r@{}}
\toprule
\textbf{Data} & \textbf{Pos./user} & \textbf{MCCLK} & \textbf{LightGCN} & \textbf{Cost} \\
\midrule
Movie & 62.4 & 0.9373 & 0.9392 & $-0.0019$ \\
Music & 11.3 & 0.8655 & 0.8400 & $+0.0255$ \\
Book  &  3.9 & 0.7673 & 0.7015 & $+0.0658$ \\
\bottomrule
\end{tabular}
\end{table}

Running the same protocol on a backbone with no knowledge graph asks what the
graph was contributing in the first place. Table~\ref{tab:headroom} reports
the cost of removing it against how dense the collaborative signal already is.
On movie the KG-free baseline is $0.0019$ AUC \emph{higher} than the KG-aware
one, a difference inside the floor of Sec.~\ref{sec:design:noise}: removing
the knowledge graph costs nothing. On music the cost is $+0.0255$ and
on book $+0.0658$, ordered exactly inversely to the average number of positive
interactions per user, which is $62.4$, $11.3$ and $3.9$. With three datasets
no correlation test can reach significance, the smallest attainable two-sided
$p$ for a perfect rank correlation at $n=3$ being $0.333$, so this is an
ordering and nothing more.

To make sure this result does not come from the architectural differences
between MCCLK and LightGCN, we also ran the experiment inside MCCLK, removing
only the knowledge graph's background subgraph. Deleting movie's
entity-to-entity edges, $1{,}221{,}213$ of its $1{,}241{,}995$ triples, leaves
the baseline at $0.9375$ against $0.9373$ with the full graph, a difference an
order of magnitude inside the floor. The graph's bulk contributes nothing on
movie, and nothing else was removed with it.

The reading is a ceiling effect. Movie's collaborative signal is dense enough
that the model is already near its attainable accuracy, so neither the
knowledge graph nor an LLM embedding has room left to contribute. This is why
every movie entry in Table~\ref{tab:main} is small, and it explains the
near-tie between the item and user sides there better than any property of the
two sides. It extends to an external channel what CKAN~\cite{ckan} observed
qualitatively for the knowledge-graph channel.

\subsection{Density, and what the graph already holds}
\label{sec:results:density}

The density reading was so far an ordering across three datasets. To test it
directly, we thinned MovieLens-1M's training interactions to $50$, $25$ and
$10\%$ (uniformly at random, and per user), leaving the evaluation set and the
knowledge graph untouched, and compared \method{} with its own
backbone's baseline at each level (Fig.~\ref{fig:density}a). On
LightGCN the gain grows as the data thins, from $+0.0022$ AUC on the full data
to $+0.0137$ (random) and $+0.0185$ (per user) at $10\%$, six to eight times
larger. On MCCLK it stays between $+0.0035$ and $+0.0055$ at every thinned
level. The graph accounts for the difference. At $10\%$ the knowledge-aware
baseline leads LightGCN by $0.0160$ AUC (random) and $0.0205$ (per user), and
\method{} closes $86$ and $90\%$ of that gap on LightGCN: it supplies what
MCCLK already receives from the graph. The item-level triples bear this out.
The similarity they induce between items agrees with the LLM embedding on
MovieLens-1M ($\rho=0.32$ over item pairs) and on neither Book-Crossing
($0.02$) nor Last.FM ($0.05$) (Fig.~\ref{fig:density}b,c). On MovieLens-1M the agreement comes almost entirely
from one relation, genre ($\rho=0.41$), which the document also states in its
Genres field; Last.FM's graph holds essentially no genre triples and
Book-Crossing's a category-like relation for $4.5\%$ of items, while both
documents carry one. How much \method{} can add therefore depends on
density, and on how much of what it carries the graph already holds.

\begin{table*}[!t]
\centering
\caption{What the injected document is made of: item-side
\texttt{fusion\_train}, with only the embedded document varied. \emph{Visual only} is the vision--language description of the image
alone, \emph{text only} the metadata without it, and \emph{text\,+\,visual}
the complete document used elsewhere; \emph{multimodal} is
\texttt{gemini-embedding-2}, which reads the image directly (and also replaces
the embedding model). \textbf{Bold}: AUC above the row's baseline. Reading: on Music and Book the text-only document recovers the gain of the complete one (within $0.0044$ AUC in all cells) and the visual description alone gives less; the multimodal embedding does not beat text-only beyond the floor in any cell, and is lower on Music and Book.}
\label{tab:ablation-source}
\footnotesize
\begin{tabular}{@{}ll cc cc cc cc cc@{}}
\toprule
& & \multicolumn{2}{c}{\textbf{Baseline}} & \multicolumn{2}{c}{\textbf{Visual only}}
& \multicolumn{2}{c}{\textbf{Text only}} & \multicolumn{2}{c}{\textbf{Text\,+\,visual}}
& \multicolumn{2}{c}{\textbf{Multimodal}} \\
\cmidrule(lr){3-4}\cmidrule(lr){5-6}\cmidrule(lr){7-8}\cmidrule(lr){9-10}\cmidrule(lr){11-12}
\textbf{Backbone} & \textbf{Data} & AUC & F1 & AUC & F1 & AUC & F1 & AUC & F1 & AUC & F1 \\
\midrule
\multirow{3}{*}{MCCLK} & Movie & 0.9373 & 0.8650 & 0.9372 & 0.8645 & \textbf{0.9392} & 0.8659 & \textbf{0.9386} & 0.8656 & \textbf{0.9394} & 0.8683 \\
 & Music & 0.8655 & 0.7849 & \textbf{0.8840} & 0.7971 & \textbf{0.9222} & 0.8449 & \textbf{0.9201} & 0.8404 & \textbf{0.9210} & 0.8381 \\
 & Book & 0.7673 & 0.6835 & \textbf{0.7707} & 0.6796 & \textbf{0.7903} & 0.6981 & \textbf{0.7947} & 0.7023 & \textbf{0.7790} & 0.6810 \\
\midrule
\multirow{3}{*}{LightGCN} & Movie & 0.9392 & 0.8650 & \textbf{0.9397} & 0.8684 & \textbf{0.9406} & 0.8720 & \textbf{0.9414} & 0.8717 & \textbf{0.9411} & 0.8685 \\
 & Music & 0.8400 & 0.7527 & \textbf{0.8656} & 0.7777 & \textbf{0.9036} & 0.8209 & \textbf{0.9010} & 0.8174 & \textbf{0.9021} & 0.8164 \\
 & Book & 0.7015 & 0.6422 & \textbf{0.7393} & 0.6631 & \textbf{0.7589} & 0.6766 & \textbf{0.7601} & 0.6902 & \textbf{0.7341} & 0.6427 \\
\bottomrule
\end{tabular}
\end{table*}

\begin{table}[!t]
\caption{Book: $327$ warm and $173$ cold-start users (no training
positives). Recall@10 with its change over the baseline, and the distinct
items across the top-10 lists of each group (of $3{,}270$ for warm and
$1{,}730$ for cold-start users). \emph{Item}
and \emph{User}: \texttt{fusion\_train} on that side; \emph{User, gated} adds
the gate of Appendix~\ref{app:mechanisms} ($\tau=5$ on MCCLK, $\tau=2$ on
LightGCN), examined on cold-start users only. \emph{Most popular} is a
non-personalised benchmark that ranks items by their number of training
positives, over the same users and candidate set. Reading: user-side injection gives cold-start users the largest gain ($+68\%$ on MCCLK) but collapses their lists to $15$ distinct items, and a non-personalised most-popular list ($0.1503$) is above every configuration: the gain is a recovered popularity prior.}
\label{tab:coldstart}
\centering
\footnotesize
\setlength{\tabcolsep}{2.8pt}
\begin{tabular}{@{}llrrrrrr@{}}
\toprule
& & \multicolumn{3}{c}{Warm} & \multicolumn{3}{c}{Cold-start} \\
\cmidrule(lr){3-5}\cmidrule(lr){6-8}
Backbone & Config. & R@10 & $\Delta$ & Distinct & R@10 & $\Delta$ & Distinct \\
\midrule
\multirow{4}{*}{MCCLK}
 & Baseline    & 0.0412 & ---     & 480 & 0.0848 & ---     & 325 \\
 & Item        & 0.0456 & $+11\%$ & 482 & 0.1233 & $+45\%$ & 318 \\
 & User        & 0.0512 & $+24\%$ & 106 & 0.1426 & $+68\%$ & 15 \\
 & User, gated & ---    & ---     & --- & 0.1484 & $+75\%$ & 13 \\
\midrule
\multirow{4}{*}{LightGCN}
 & Baseline    & 0.0409 & ---     & 202 & 0.0886 & ---     & 160 \\
 & Item        & 0.0495 & $+21\%$ & 171 & 0.0925 & $+4\%$  & 163 \\
 & User        & 0.0484 & $+18\%$ & 150 & 0.1137 & $+28\%$ & 100 \\
 & User, gated & ---    & ---     & --- & 0.1387 & $+57\%$ & 13 \\
\midrule
\multicolumn{2}{l}{Most popular} & 0.0474 & --- & 15 & 0.1503 & --- & 10 \\
\bottomrule
\end{tabular}
\end{table}

\subsection{Cold-start users}
\label{sec:results:coldstart}

Table~\ref{tab:coldstart} splits Recall@10 by whether a user has any training
interactions. User-side injection gives cold-start users the largest relative
gain on both backbones, $+68\%$ on MCCLK and $+28\%$ on LightGCN, against
$+45\%$ and $+4\%$ for item-side injection. A non-personalised most-popular
list, however, reaches $0.1503$, above every configuration in the table, so
the gain is the recovery of a popularity prior rather than personalisation.

\paragraph{One list for the whole group.} Every cold-start user receives the
same fallback profile (Sec.~\ref{sec:method:signals}), and what varies between
them comes only from random initialisation and sampled negatives. The top-10
lists confirm it: with user-side injection MCCLK shows its $173$ sampled
cold-start users $15$ distinct items, against $325$ at baseline and $10$ for
the popularity list. LightGCN keeps more variation ($100$ against $160$) and
gains less. The channel replaces an uninformative individual signal with a
population prior, and MCCLK's plain fusion does so more completely.

\paragraph{Warm users: variety without a loss in recall.} MCCLK's baseline
shows its $327$ warm users $480$ distinct items and reaches Recall@10 of
$0.0412$; the popularity list shows $15$ and reaches $0.0474$. User-side
injection removes most of the baseline's variety ($106$ items) yet stays at the
popularity list's level or above, $0.0512$ (paired difference to popularity
$+0.0039$, $95\%$ interval $-0.002$ to $+0.010$): seven times the coverage at
no measurable loss in Recall@10. The measure is variety across users, not
within a list, and on LightGCN the difference to popularity is too small to
separate at this sample size.

Four biases bound this result. It rests on one dataset: book is the only one
with a cold-start population large enough to report ($13.40\%$, against
$0.02\%$ and $0.16\%$). Cold-start here means single-interaction, not new:
$162$ of the $173$ sampled users have exactly one positive in the entire
dataset, which the row-level split placed in the evaluation fold. The sample
over-represents them ($34.6\%$ against $13.40\%$), and the macro-averaged
metric inflates the recall of users with few test positives. All four apply
identically across configurations, so the relative comparisons stand while the
absolute values do not.

\subsection{Rich text makes imagery redundant}
\label{sec:results:ablation}

The injected document joins item metadata with a vision--language
description of the item's image. Embedding each half alone
(Table~\ref{tab:ablation-source}; item-side pre-propagation fusion, with
only the document varied) shows that the image carries signal of
its own, and that on these catalogues the text already carries it.

\paragraph{Alone, the image carries signal.} A document holding only the
description of the cover or poster, with no title, genre or summary, beats
the baseline on both sparser datasets: $+0.0378$ AUC on LightGCN/book,
$+0.0256$ on LightGCN/music and $+0.0185$ on MCCLK/music, all above their
floors (Sec.~\ref{sec:design:noise}) and $65\%$, $42\%$ and $34\%$ of what
the complete document is worth in the same cell. Only MCCLK/book ($+0.0034$)
stays inside its floor. On movie it is worth nothing, as is every channel
there (Sec.~\ref{sec:results:headroom}).

\paragraph{Added to the text, it is worth nothing.} In all six cells the
complete document and the text-only one lie within the floor of each other,
the largest gap being $0.0044$ AUC, and text-only is ahead in three of them.
The image's signal is not lost when it is dropped; it is already present in
the metadata, the titles, genres or categories and the overviews,
descriptions and biographies retrieved for each item. Where such text exists
it suffices, and the vision--language calls, billed per item, are the part of
the pipeline a platform can omit. Nor does the image help when a multimodal
embedding model reads it directly (Table~\ref{tab:ablation-source}): it does
not exceed text alone beyond the noise floor in any cell.

\begin{table}[!t]
\centering
\caption{Embedding the knowledge graph itself. \emph{KG-text} replaces the
injected document with a verbalization of the item's own one-hop KG facts
(e.g.\ ``Director: \ldots. Starring: \ldots. Genre: \ldots.''), with no title
and nothing the graph does not contain; every other setting is that of
\emph{text\,+\,visual}. Item-side pre-propagation fusion.
\textbf{Bold} marks an AUC above the baseline of that row;
\underline{underlined}, the best AUC of the row.}
\label{tab:kgtext}
\footnotesize
\setlength{\tabcolsep}{3.5pt}
\begin{tabular}{@{}ll cc cc cc@{}}
\toprule
& & \multicolumn{2}{c}{\textbf{Baseline}} & \multicolumn{2}{c}{\textbf{Text\,+\,visual}}
& \multicolumn{2}{c}{\textbf{KG-text}} \\
\cmidrule(lr){3-4}\cmidrule(lr){5-6}\cmidrule(lr){7-8}
\textbf{Backbone} & \textbf{Data} & AUC & F1 & AUC & F1 & AUC & F1 \\
\midrule
\multirow{3}{*}{MCCLK} & Movie & 0.9373 & 0.8650 & \underline{\textbf{0.9386}} & 0.8656 & \textbf{0.9381} & 0.8676 \\
 & Music & 0.8655 & 0.7849 & \underline{\textbf{0.9201}} & 0.8404 & \textbf{0.8780} & 0.7947 \\
 & Book & 0.7673 & 0.6835 & \underline{\textbf{0.7947}} & 0.7023 & \textbf{0.7684} & 0.6724 \\
\midrule
\multirow{3}{*}{LightGCN} & Movie & 0.9392 & 0.8650 & \underline{\textbf{0.9414}} & 0.8717 & \textbf{0.9400} & 0.8712 \\
 & Music & 0.8400 & 0.7527 & \underline{\textbf{0.9010}} & 0.8174 & \textbf{0.8626} & 0.7710 \\
 & Book & 0.7015 & 0.6422 & \underline{\textbf{0.7601}} & 0.6902 & \textbf{0.7433} & 0.6694 \\
\bottomrule
\end{tabular}
\end{table}

\subsection{The knowledge graph as the document}
\label{sec:results:kgtext}

If the document helps because it carries what the graph lacks
(Sec.~\ref{sec:results:density}), a document built from the graph alone should
be worth little to a backbone that already propagates over that graph, and
more to one that never sees it. We verbalize each item's one-hop KG facts and
embed the result in place of the document (Table~\ref{tab:kgtext}). The
released graphs are anonymized, so tail entities are named by set alignment
against external metadata, which serves only as a dictionary: a name enters an
item's text only if a triple links the item to the entity it names. The
verbalization covers $92\%$, $97\%$ and $31\%$ of the item-headed triples on
movie, book and music; the rest, mostly music's film links, cannot be named.

\paragraph{The graph's own content helps only the backbone without it.} On
LightGCN the graph-derived document clears the floor on both sparser datasets,
$+0.0418$ AUC on book and $+0.0226$ on music, $71\%$ and $37\%$ of what the
complete document is worth there. On MCCLK it is worth $+0.0011$ on book,
inside the floor and $4\%$ of the complete document's gain, and $+0.0125$ on
music, just above it. On movie it adds $+0.0008$ on both backbones, as every
channel does there (Sec.~\ref{sec:results:headroom}). The same text is worth
far more to the backbone that lacks the graph than to the one built on it, so
on MCCLK nearly all of what the external document contributes is content the
graph does not already hold.

\section{Conclusion}
\label{sec:conclusion}

The text that a knowledge-aware recommender gives to a language model is
usually already inside the system: the fields a dataset provides, or the
triples of its own knowledge graph. \method{} sources it from outside instead,
from public Web services and from the items' own imagery, and gives the
resulting channel to a knowledge-aware, multi-view contrastive host and to a
knowledge-graph-free one under one protocol, judging every difference against
a noise floor measured per dataset.

The channel pays off where the system lacks what it carries. On Book-Crossing
and Last.FM, where its item similarities barely agree with those the knowledge
graph induces, it improves both backbones beyond the noise floor, and on MCCLK
it gives the best AUC and F1 in our comparison. That gain is carried by the
content sourced from outside the graph: on MCCLK, a document written from the
item's own graph facts recovers only a small part of it. How much there is to gain is
set by interaction density: on the densest dataset no injection clears the
floor and removing the knowledge graph costs nothing, while thinning that
dataset's interactions makes the gain on LightGCN six to eight times larger.
Within the document, imagery carries signal on its own but adds nothing once
rich text is present. And the cold-start gain is a population prior rather
than personalisation: cold-start users receive almost one shared list.

The practical consequence is a pre-flight check for a platform deciding
whether to enrich its catalogue. Density is known before any training: on a
dense catalogue an external channel has little left to add, while on a sparse
one it is worth sourcing, with the item side the place to begin. Where
descriptive text is available, the vision--language step can be omitted.

Three limitations bound these conclusions. The density regularity rests on
three datasets and one thinning experiment. The two backbones differ in both
the knowledge graph and the contrastive objective, which the
background-subgraph ablation separates on one dataset only; a KG-free
contrastive host was not run. The cold-start analysis rests on one dataset,
where cold-start users have a single interaction rather than none.

\section*{Reproducibility}

All code, including the modified backbone, the injection mechanisms and
the evaluation scripts, will be released upon publication, together with
the item embeddings of all three datasets, the vision--language
descriptions they were built from, and the scripts that query the Web
services. The prompts are given in Appendix~\ref{app:prompts}.

\bibliographystyle{ACM-Reference-Format}
\bibliography{references}

@inproceedings{mcclk,
  author    = {Zou, Ding and Wei, Wei and Mao, Xian-Ling and Wang, Ziyang and
               Qiu, Minghui and Zhu, Feida and Cao, Xin},
  title     = {Multi-level Cross-view Contrastive Learning for Knowledge-aware
               Recommender System},
  booktitle = {Proceedings of the 45th International ACM SIGIR Conference on
               Research and Development in Information Retrieval},
  series    = {SIGIR '22},
  year      = {2022},
  pages     = {1358--1368},
  publisher = {ACM}
}

@inproceedings{lightgcn,
  author    = {He, Xiangnan and Deng, Kuan and Wang, Xiang and Li, Yan and
               Zhang, Yongdong and Wang, Meng},
  title     = {{LightGCN}: Simplifying and Powering Graph Convolution Network
               for Recommendation},
  booktitle = {Proceedings of the 43rd International ACM SIGIR Conference on
               Research and Development in Information Retrieval},
  series    = {SIGIR '20},
  year      = {2020},
  pages     = {639--648},
  publisher = {ACM}
}

@inproceedings{cke,
  author    = {Zhang, Fuzheng and Yuan, Nicholas Jing and Lian, Defu and
               Xie, Xing and Ma, Wei-Ying},
  title     = {Collaborative Knowledge Base Embedding for Recommender Systems},
  booktitle = {Proceedings of the 22nd ACM SIGKDD International Conference on
               Knowledge Discovery and Data Mining},
  series    = {KDD '16},
  year      = {2016},
  pages     = {353--362},
  publisher = {ACM}
}

@inproceedings{ripplenet,
  author    = {Wang, Hongwei and Zhang, Fuzheng and Wang, Jialin and
               Zhao, Miao and Li, Wenjie and Xie, Xing and Guo, Minyi},
  title     = {{RippleNet}: Propagating User Preferences on the Knowledge Graph
               for Recommender Systems},
  booktitle = {Proceedings of the 27th ACM International Conference on
               Information and Knowledge Management},
  series    = {CIKM '18},
  year      = {2018},
  pages     = {417--426},
  publisher = {ACM}
}

@inproceedings{kgat,
  author    = {Wang, Xiang and He, Xiangnan and Cao, Yixin and Liu, Meng and
               Chua, Tat-Seng},
  title     = {{KGAT}: Knowledge Graph Attention Network for Recommendation},
  booktitle = {Proceedings of the 25th ACM SIGKDD International Conference on
               Knowledge Discovery and Data Mining},
  series    = {KDD '19},
  year      = {2019},
  pages     = {950--958},
  publisher = {ACM}
}

@inproceedings{ckan,
  author    = {Wang, Ze and Lin, Guangyan and Tan, Huobin and Chen, Qinghong and
               Liu, Xiyang},
  title     = {{CKAN}: Collaborative Knowledge-aware Attentive Network for
               Recommender Systems},
  booktitle = {Proceedings of the 43rd International ACM SIGIR Conference on
               Research and Development in Information Retrieval},
  series    = {SIGIR '20},
  year      = {2020},
  pages     = {219--228},
  publisher = {ACM}
}

@inproceedings{kgin,
  author    = {Wang, Xiang and Huang, Tinglin and Wang, Dingxian and
               Yuan, Yancheng and Liu, Zhenguang and He, Xiangnan and
               Chua, Tat-Seng},
  title     = {Learning Intents behind Interactions with Knowledge Graph for
               Recommendation},
  booktitle = {Proceedings of the Web Conference 2021},
  series    = {WWW '21},
  year      = {2021},
  pages     = {878--887},
  publisher = {ACM}
}

@inproceedings{sgl,
  author    = {Wu, Jiancan and Wang, Xiang and Feng, Fuli and He, Xiangnan and
               Chen, Liang and Lian, Jianxun and Xie, Xing},
  title     = {Self-supervised Graph Learning for Recommendation},
  booktitle = {Proceedings of the 44th International ACM SIGIR Conference on
               Research and Development in Information Retrieval},
  series    = {SIGIR '21},
  year      = {2021},
  pages     = {726--735},
  publisher = {ACM}
}

@inproceedings{kgcl,
  author    = {Yang, Yuhao and Huang, Chao and Xia, Lianghao and Li, Chenliang},
  title     = {Knowledge Graph Contrastive Learning for Recommendation},
  booktitle = {Proceedings of the 45th International ACM SIGIR Conference on
               Research and Development in Information Retrieval},
  series    = {SIGIR '22},
  year      = {2022},
  pages     = {1434--1443},
  publisher = {ACM}
}

@inproceedings{simgcl,
  author    = {Yu, Junliang and Yin, Hongzhi and Xia, Xin and Chen, Tong and
               Cui, Lizhen and Nguyen, Quoc Viet Hung},
  title     = {Are Graph Augmentations Necessary? {S}imple Graph Contrastive
               Learning for Recommendation},
  booktitle = {Proceedings of the 45th International ACM SIGIR Conference on
               Research and Development in Information Retrieval},
  series    = {SIGIR '22},
  year      = {2022},
  pages     = {1294--1303},
  publisher = {ACM}
}

@article{xsimgcl,
  author  = {Yu, Junliang and Xia, Xin and Chen, Tong and Cui, Lizhen and
             Nguyen, Quoc Viet Hung and Yin, Hongzhi},
  title   = {{XSimGCL}: Towards Extremely Simple Graph Contrastive Learning for
             Recommendation},
  journal = {IEEE Transactions on Knowledge and Data Engineering},
  year    = {2024},
  volume  = {36},
  number  = {2},
  pages   = {913--926}
}

@inproceedings{kgrec,
  author    = {Yang, Yuhao and Huang, Chao and Xia, Lianghao and Huang, Chunzhen},
  title     = {Knowledge Graph Self-Supervised Rationalization for Recommendation},
  booktitle = {Proceedings of the 29th ACM SIGKDD Conference on Knowledge
               Discovery and Data Mining},
  series    = {KDD '23},
  year      = {2023},
  pages     = {3046--3056},
  publisher = {ACM}
}

@misc{simkgcl,
  author       = {Ye, Haibo and Li, Xinjie and Yao, Yuan and Tong, Hanghang},
  title        = {On the Sweet Spot of Contrastive Views for Knowledge-enhanced
                  Recommendation},
  howpublished = {arXiv preprint arXiv:2309.13384},
  year         = {2023}
}

@misc{kgtrimmer,
  author       = {Lin, Fake and Zhu, Xi and Zhao, Ziwei and Huang, Deqiang and
                  Yu, Yu and Li, Xueying and Zheng, Zhi and Xu, Tong and
                  Chen, Enhong},
  title        = {Knowledge Graph Pruning for Recommendation},
  howpublished = {arXiv preprint arXiv:2405.11531},
  year         = {2024}
}

@inproceedings{diffkg,
  author    = {Jiang, Yangqin and Yang, Yuhao and Xia, Lianghao and Huang, Chao},
  title     = {{DiffKG}: Knowledge Graph Diffusion Model for Recommendation},
  booktitle = {Proceedings of the 17th ACM International Conference on Web
               Search and Data Mining},
  series    = {WSDM '24},
  year      = {2024},
  pages     = {313--321},
  publisher = {ACM}
}

@inproceedings{rlmrec,
  author    = {Ren, Xubin and Wei, Wei and Xia, Lianghao and Su, Lixin and
               Cheng, Suqi and Wang, Junfeng and Yin, Dawei and Huang, Chao},
  title     = {Representation Learning with Large Language Models for
               Recommendation},
  booktitle = {Proceedings of the ACM Web Conference 2024},
  series    = {WWW '24},
  year      = {2024},
  pages     = {3464--3475},
  publisher = {ACM}
}

@inproceedings{llmrec,
  author    = {Wei, Wei and Ren, Xubin and Tang, Jiabin and Wang, Qinyong and
               Su, Lixin and Cheng, Suqi and Wang, Junfeng and Yin, Dawei and
               Huang, Chao},
  title     = {{LLMRec}: Large Language Models with Graph Augmentation for
               Recommendation},
  booktitle = {Proceedings of the 17th ACM International Conference on Web
               Search and Data Mining},
  series    = {WSDM '24},
  year      = {2024},
  pages     = {806--815},
  publisher = {ACM}
}

@inproceedings{kar,
  author    = {Xi, Yunjia and Liu, Weiwen and Lin, Jianghao and Cai, Xiaoling and
               Zhu, Hong and Zhu, Jieming and Chen, Bo and Tang, Ruiming and
               Zhang, Weinan and Yu, Yong},
  title     = {Towards Open-World Recommendation with Knowledge Augmentation
               from Large Language Models},
  booktitle = {Proceedings of the 18th ACM Conference on Recommender Systems},
  series    = {RecSys '24},
  year      = {2024},
  pages     = {12--22},
  publisher = {ACM},
  doi       = {10.1145/3640457.3688104}
}

@article{llmknowrec,
  author  = {Liu, Jianfang and Yi, Baolin and Zhang, Huanyu and Shen, Xiaoxuan and
             Song, Lingling and Lei, Yu and Zheng, Hao},
  title   = {Modeling semantic representation with {LLM}-enhanced for
             knowledge-aware recommendation},
  journal = {Information Processing and Management},
  year    = {2026},
  volume  = {63},
  pages   = {104387}
}

@misc{xreflect,
  author       = {Lyu, Hanjia and Rossi, Ryan A. and Chen, Xiang and
                  Tanjim, Md Mehrab and Petrangeli, Stefano and
                  Sarkhel, Somdeb and Luo, Jiebo},
  title        = {{X-Reflect}: Cross-Reflection Prompting for Multimodal
                  Recommendation},
  howpublished = {arXiv preprint arXiv:2408.15172},
  year         = {2024}
}

@misc{recgpt4v,
  author       = {Liu, Yuqing and Wang, Yu and Sun, Lichao and Yu, Philip S.},
  title        = {{Rec-GPT4V}: Multimodal Recommendation with Large
                  Vision-Language Models},
  howpublished = {arXiv preprint arXiv:2402.08670},
  year         = {2024}
}

@inproceedings{lattice,
  author    = {Zhang, Jinghao and Zhu, Yanqiao and Liu, Qiang and Wu, Shu and
               Wang, Shuhui and Wang, Liang},
  title     = {Mining Latent Structures for Multimedia Recommendation},
  booktitle = {Proceedings of the 29th ACM International Conference on
               Multimedia},
  series    = {MM '21},
  year      = {2021},
  pages     = {3872--3880},
  publisher = {ACM}
}

@inproceedings{bpr,
  author    = {Rendle, Steffen and Freudenthaler, Christoph and
               Gantner, Zeno and Schmidt-Thieme, Lars},
  title     = {{BPR}: Bayesian Personalized Ranking from Implicit Feedback},
  booktitle = {Proceedings of the 25th Conference on Uncertainty in Artificial
               Intelligence},
  series    = {UAI '09},
  year      = {2009},
  pages     = {452--461}
}

@inproceedings{vbpr,
  author    = {He, Ruining and McAuley, Julian},
  title     = {{VBPR}: Visual Bayesian Personalized Ranking from Implicit
               Feedback},
  booktitle = {Proceedings of the Thirtieth AAAI Conference on Artificial
               Intelligence (AAAI)},
  year      = {2016}
}

@inproceedings{mmgcn,
  author    = {Wei, Yinwei and Wang, Xiang and Nie, Liqiang and He, Xiangnan and
               Hong, Richang and Chua, Tat-Seng},
  title     = {{MMGCN}: Multi-modal Graph Convolution Network for Personalized
               Recommendation of Micro-video},
  booktitle = {Proceedings of the 27th ACM International Conference on
               Multimedia (MM)},
  year      = {2019}
}

@inproceedings{grcn,
  author    = {Wei, Yinwei and Wang, Xiang and Nie, Liqiang and He, Xiangnan and
               Chua, Tat-Seng},
  title     = {Graph-Refined Convolutional Network for Multimedia
               Recommendation with Implicit Feedback},
  booktitle = {Proceedings of the 28th ACM International Conference on
               Multimedia (MM)},
  year      = {2020},
  doi       = {10.1145/3394171.3413556}
}

@inproceedings{freedom,
  author    = {Zhou, Xin and Shen, Zhiqi},
  title     = {A Tale of Two Graphs: Freezing and Denoising Graph Structures
               for Multimodal Recommendation},
  booktitle = {Proceedings of the 31st ACM International Conference on
               Multimedia (MM)},
  year      = {2023},
  doi       = {10.1145/3581783.3611943}
}

@inproceedings{mgcn,
  author    = {Yu, Penghang and Tan, Zhiyi and Lu, Guanming and Bao, Bing-Kun},
  title     = {Multi-View Graph Convolutional Network for Multimedia
               Recommendation},
  booktitle = {Proceedings of the 31st ACM International Conference on
               Multimedia (MM)},
  year      = {2023},
  doi       = {10.1145/3581783.3613915}
}

@inproceedings{lgmrec,
  author    = {Guo, Zhiqiang and Li, Jianjun and Li, Guohui and
               Wang, Chaoyang and Shi, Si and Ruan, Bin},
  title     = {{LGMRec}: Local and Global Graph Learning for Multimodal
               Recommendation},
  booktitle = {Proceedings of the Thirty-Eighth AAAI Conference on Artificial
               Intelligence (AAAI)},
  year      = {2024}
}

@inproceedings{mllmmsr,
  author    = {Ye, Yuyang and Zheng, Zhi and Shen, Yishan and Wang, Tianshu and
               Zhang, Hengruo and Zhu, Peijun and Yu, Runlong and Zhang, Kai and
               Xiong, Hui},
  title     = {Harnessing Multimodal Large Language Models for Multimodal
               Sequential Recommendation},
  booktitle = {Proceedings of the AAAI Conference on Artificial Intelligence},
  volume    = {39},
  number    = {12},
  pages     = {13069--13077},
  year      = {2025},
  doi       = {10.1609/aaai.v39i12.33426}
}

@inproceedings{ctrl,
  author    = {Li, Xiangyang and Chen, Bo and Hou, Lu and Tang, Ruiming},
  title     = {{CTRL}: Connect Collaborative and Language Model for {CTR}
               Prediction},
  booktitle = {Proceedings of the ACM Conference on Recommender Systems
               (RecSys)},
  year      = {2023}
}

@inproceedings{once,
  author    = {Liu, Qijiong and Chen, Nuo and Sakai, Tetsuya and Wu, Xiao-Ming},
  title     = {{ONCE}: Boosting Content-based Recommendation with Both Open- and
               Closed-source Large Language Models},
  booktitle = {Proceedings of the 17th ACM International Conference on Web
               Search and Data Mining (WSDM)},
  year      = {2024}
}

@inproceedings{colakg,
  author    = {Cui, Ziqiang and Weng, Yunpeng and Tang, Xing and Lyu, Fuyuan and
               Liu, Dugang and He, Xiuqiang and Ma, Chen},
  title     = {Comprehending Knowledge Graphs with Large Language Models for
               Recommender Systems},
  booktitle = {Proceedings of the 48th International ACM SIGIR Conference on
               Research and Development in Information Retrieval},
  series    = {SIGIR '25},
  year      = {2025},
  publisher = {ACM},
  doi       = {10.1145/3726302.3729932}
}

@inproceedings{dcgl,
  author    = {Zou, Xinchi and Su, Tongzhenzhi and Li, Jianjun and Fu, Yuan and
               Liu, Chang and Deng, Zhiying and Shen, Zhiwei},
  title     = {{DCGL}: Dual-Channel Graph Learning with Large Language Models
               for Knowledge-Aware Recommendation},
  booktitle = {Proceedings of the 49th International ACM SIGIR Conference on
               Research and Development in Information Retrieval},
  series    = {SIGIR '26},
  year      = {2026},
  publisher = {ACM},
  doi       = {10.1145/3805712.3809546}
}

@inproceedings{per,
  author    = {Yu, Xiao and Ren, Xiang and Sun, Yizhou and Gu, Quanquan and
               Sturt, Bradley and Khandelwal, Urvashi and Norick, Brandon and
               Han, Jiawei},
  title     = {Personalized Entity Recommendation: A Heterogeneous Information
               Network Approach},
  booktitle = {Proceedings of the 7th ACM International Conference on Web
               Search and Data Mining},
  series    = {WSDM '14},
  year      = {2014},
  pages     = {283--292},
  publisher = {ACM},
  doi       = {10.1145/2556195.2556259}
}

@inproceedings{kgcn,
  author    = {Wang, Hongwei and Zhao, Miao and Xie, Xing and Li, Wenjie and
               Guo, Minyi},
  title     = {Knowledge Graph Convolutional Networks for Recommender Systems},
  booktitle = {The World Wide Web Conference},
  series    = {WWW '19},
  year      = {2019},
  pages     = {3307--3313},
  publisher = {ACM},
  doi       = {10.1145/3308558.3313417}
}

@inproceedings{kgnnls,
  author    = {Wang, Hongwei and Zhang, Fuzheng and Zhang, Mengdi and
               Leskovec, Jure and Zhao, Miao and Li, Wenjie and Wang, Zhongyuan},
  title     = {Knowledge-aware Graph Neural Networks with Label Smoothness
               Regularization for Recommender Systems},
  booktitle = {Proceedings of the 25th ACM SIGKDD International Conference on
               Knowledge Discovery \& Data Mining},
  series    = {KDD '19},
  year      = {2019},
  pages     = {968--977},
  publisher = {ACM},
  doi       = {10.1145/3292500.3330836}
}

@article{movielens,
  author    = {Harper, F. Maxwell and Konstan, Joseph A.},
  title     = {The {MovieLens} Datasets: History and Context},
  journal   = {ACM Transactions on Interactive Intelligent Systems},
  volume    = {5},
  number    = {4},
  pages     = {1--19},
  year      = {2015},
  doi       = {10.1145/2827872}
}

@inproceedings{hetrec,
  author    = {Cantador, Iv{\'a}n and Brusilovsky, Peter and Kuflik, Tsvi},
  title     = {Second Workshop on Information Heterogeneity and Fusion in
               Recommender Systems ({HetRec} 2011)},
  booktitle = {Proceedings of the Fifth ACM Conference on Recommender Systems},
  series    = {RecSys '11},
  year      = {2011},
  pages     = {387--388},
  publisher = {ACM},
  doi       = {10.1145/2043932.2044016}
}

@inproceedings{bookcrossing,
  author    = {Ziegler, Cai-Nicolas and McNee, Sean M. and Konstan, Joseph A.
               and Lausen, Georg},
  title     = {Improving Recommendation Lists through Topic Diversification},
  booktitle = {Proceedings of the 14th International Conference on World Wide
               Web},
  series    = {WWW '05},
  year      = {2005},
  publisher = {ACM},
  doi       = {10.1145/1060745.1060754}
}

@misc{qwen3emb,
  author       = {Zhang, Yanzhao and Li, Mingxin and Long, Dingkun and
                  Zhang, Xin and Lin, Huan and Yang, Baosong and Xie, Pengjun and
                  Yang, An and Liu, Dayiheng and Lin, Junyang and Huang, Fei and
                  Zhou, Jingren},
  title        = {{Qwen3 Embedding}: Advancing Text Embedding and Reranking
                  Through Foundation Models},
  howpublished = {arXiv preprint arXiv:2506.05176},
  year         = {2025}
}

@misc{gemini25,
  author       = {Comanici, Gheorghe and others},
  title        = {{Gemini 2.5}: Pushing the Frontier with Advanced Reasoning,
                  Multimodality, Long Context, and Next Generation Agentic
                  Capabilities},
  howpublished = {arXiv preprint arXiv:2507.06261},
  year         = {2025}
}

@article{figueroa2015slr,
  author    = {Figueroa, Cristhian and Vagliano, Iacopo and Rodr{\'\i}guez Rocha, Oscar and Morisio, Maurizio},
  title     = {A Systematic Literature Review of Linked Data-Based Recommender Systems},
  journal   = {Concurrency and Computation: Practice and Experience},
  volume    = {27},
  number    = {17},
  pages     = {4659--4684},
  year      = {2015},
  doi       = {10.1002/cpe.3449}
}

@inproceedings{dinoia2012lod,
  author    = {Di Noia, Tommaso and Mirizzi, Roberto and Ostuni, Vito Claudio and Romito, Davide and Zanker, Markus},
  title     = {Linked Open Data to Support Content-Based Recommender Systems},
  booktitle = {Proceedings of the 8th International Conference on Semantic Systems (I-SEMANTICS '12)},
  year      = {2012},
  pages     = {1--8},
  publisher = {ACM},
  doi       = {10.1145/2362499.2362501}
}

@inproceedings{ostuni2013topn,
  author    = {Ostuni, Vito Claudio and Di Noia, Tommaso and Di Sciascio, Eugenio and Mirizzi, Roberto},
  title     = {Top-{N} Recommendations from Implicit Feedback Leveraging Linked Open Data},
  booktitle = {Proceedings of the 7th ACM Conference on Recommender Systems (RecSys '13)},
  year      = {2013},
  pages     = {85--92},
  publisher = {ACM},
  doi       = {10.1145/2507157.2507172}
}

@article{zhao2019kb4rec,
  author    = {Zhao, Wayne Xin and He, Gaole and Yang, Kunlin and Dou, Hongjian and Huang, Jin and Ouyang, Siqi and Wen, Ji-Rong},
  title     = {{KB4Rec}: A Data Set for Linking Knowledge Bases with Recommender Systems},
  journal   = {Data Intelligence},
  volume    = {1},
  number    = {2},
  pages     = {121--136},
  year      = {2019},
  doi       = {10.1162/dint_a_00008}
}

\appendix

\section{Injection mechanisms in full}
\label{app:mechanisms}

Besides \texttt{fusion\_train} (Sec.~\ref{sec:method:modes}) and the gate
(below), \texttt{fusion\_post} fuses after propagation
through a learned layer,
$\mathbf{e}^{S}_i \leftarrow \mathbf{F}([\,\mathbf{e}^{S}_i \,\|\,
\tilde{\mathbf{z}}_i\,])$, reaching the structural view only; it neither
rebuilds $\mathbf{A}$ nor moves the contrastive anchors. The tables also
report a term that attaches the embedding to the objective instead: a
symmetric InfoNCE loss between the collaborative view and the projected
embedding, through a projection head $g$ with weight $\gamma$,
\begin{equation}
\mathcal{L} \leftarrow \mathcal{L} + \gamma\,
\ell_{\text{InfoNCE}}\big(g(\mathbf{e}^{C}_i),\,
g(\tilde{\mathbf{z}}_i)\big),
\label{eq:view}
\end{equation}
and the same on the user side.

\paragraph{Sparsity-gated user injection.} A uniform user-side injection treats a user with four hundred interactions and
a user with one alike, although the first has a well-trained embedding and the
second an almost untouched random row. The injection is therefore scaled by
how little the model can have learned:
\begin{equation}
\mathbf{E}_u \leftarrow (1-\lambda_u)\,\mathbf{E}_u +
\lambda_u\,\tilde{\mathbf{p}}_u,
\qquad
\lambda_u = \frac{\tau}{\tau + |\mathcal{P}^{\text{tr}}_u|},
\label{eq:gate}
\end{equation}
applied before propagation. A user with no training positives gets
$\lambda_u{=}1$ and the profile replaces the row outright; a heavy user keeps
almost all of what was learned. LLMKnowRec~\cite{llmknowrec} gates such
embeddings on their \emph{content}, through a learned sigmoid over the
concatenated pair, and DCGL~\cite{dcgl} adds interaction frequency to that
sigmoid's input alongside both embeddings; Eq.~\eqref{eq:gate} instead takes missing evidence as its
only input, is closed form, and has no learned parameters beyond the scalar
$\tau$. The gate is used only in the cold-start analysis of
Sec.~\ref{sec:results:coldstart}, as a test of its explanation; every other
result uses ungated injection. On LightGCN, $\tau{=}2$ moves the cold-start gain from $+28\%$ to $+57\%$, collapses its cold-start lists from $100$ distinct items to $13$ and leaves global AUC unchanged ($+0.0048$, within the floor of Sec.~\ref{sec:design:noise}); on MCCLK, whose lists were already flat, $\tau{=}5$ adds little ($+68\%$ to $+75\%$) and costs $0.0103$ AUC (Table~\ref{tab:coldstart}).

\section{All configurations}
\label{app:full-sweep}
\label{app:injection-side}
\label{sec:results:where}

Table~\ref{tab:main} gives absolute AUC and F1 for every configuration.

\paragraph{Entry point.} Pre-propagation fusion beats post-propagation fusion
in $5$ of $6$ dataset\,$\times$\,backbone cells on each side; the exception on
both sides is LightGCN on book.

\paragraph{Injection side.} On movie neither side clears the floor of
$0.0034$: the item side is worth $+0.0013$ on MCCLK and $+0.0022$ on
LightGCN, the user side $+0.0029$ and $-0.0006$. On music the item side
clears the floor of $0.0114$ on both backbones ($+0.0546$, $+0.0610$), the
user side only on LightGCN ($+0.0023$, $+0.0207$). On book both sides clear
the floor of $0.0151$ on both backbones (item $+0.0274$ and $+0.0586$, user
$+0.0261$ and $+0.0320$).

\paragraph{Both sides.} Injecting both sides on music matches
the item side alone ($+0.0537$ against $+0.0546$ on MCCLK).

\begin{table*}[!tp]
\caption{Absolute AUC and F1 for every configuration, with
the text\,+\,visual embedding. \textbf{Bold}: above the backbone's baseline
(first row of each block); \underline{underline}: best in the column.
Reading: on Movie no configuration moves AUC by more than a few thousandths; on Music and Book fusion before propagation (item, user or both) gives the large gains, while using the LLM only as a contrastive view changes AUC by at most $0.0018$.}
\label{tab:main}
\centering
\small
\begin{tabular}{@{}llcccccc@{}}
\toprule
& & \multicolumn{2}{c}{\textbf{Movie}} & \multicolumn{2}{c}{\textbf{Music}} & \multicolumn{2}{c}{\textbf{Book}} \\
\cmidrule(lr){3-4}\cmidrule(lr){5-6}\cmidrule(lr){7-8}
\textbf{Backbone} & \textbf{Configuration} & AUC & F1 & AUC & F1 & AUC & F1 \\
\midrule
\multirow{8}{*}{MCCLK} & Baseline & 0.9373 & 0.8650 & 0.8655 & 0.7849 & 0.7673 & 0.6835 \\
 & item, \texttt{fusion\_post} & 0.9352 & 0.8624 & \textbf{0.9073} & \textbf{0.8341} & \textbf{0.7795} & \textbf{0.6954} \\
 & item, \texttt{fusion\_train} & \textbf{0.9386} & \textbf{0.8656} & \textbf{0.9201} & \textbf{\underline{0.8404}} & \textbf{0.7947} & \textbf{0.7023} \\
 & user, \texttt{fusion\_post} & 0.9363 & 0.8627 & 0.8452 & 0.7721 & \textbf{0.7693} & \textbf{0.6995} \\
 & user, \texttt{fusion\_train} & \textbf{0.9402} & \textbf{0.8682} & \textbf{0.8678} & \textbf{0.7875} & \textbf{0.7934} & \textbf{0.7014} \\
 & LLM as contrastive view & \textbf{0.9378} & \textbf{0.8653} & \textbf{0.8673} & \textbf{0.7880} & 0.7657 & 0.6817 \\
 & item\,+\,user, \texttt{fusion\_train} & \textbf{\underline{0.9406}} & \textbf{0.8691} & \textbf{0.9192} & \textbf{0.8327} & \textbf{0.8071} & \textbf{\underline{0.7191}} \\
 & item\,+\,user\,+\,contrastive & \textbf{0.9403} & \textbf{\underline{0.8708}} & \textbf{\underline{0.9202}} & \textbf{0.8339} & \textbf{\underline{0.8086}} & \textbf{0.7146} \\
\midrule
\multirow{8}{*}{LightGCN} & Baseline & 0.9392 & 0.8650 & 0.8400 & 0.7527 & 0.7015 & 0.6422 \\
 & item, \texttt{fusion\_post} & 0.9352 & 0.8628 & \textbf{0.8922} & \textbf{0.8156} & \textbf{\underline{0.7880}} & \textbf{\underline{0.6951}} \\
 & item, \texttt{fusion\_train} & \textbf{0.9414} & \textbf{\underline{0.8717}} & \textbf{\underline{0.9010}} & \textbf{\underline{0.8174}} & \textbf{0.7601} & \textbf{0.6902} \\
 & user, \texttt{fusion\_post} & 0.9378 & 0.8645 & 0.8221 & \textbf{0.7576} & \textbf{0.7487} & \textbf{0.6838} \\
 & user, \texttt{fusion\_train} & 0.9386 & \textbf{0.8693} & \textbf{0.8607} & \textbf{0.7552} & \textbf{0.7335} & \textbf{0.6764} \\
 & LLM as contrastive view & 0.9392 & 0.8648 & \textbf{0.8409} & \textbf{0.7550} & \textbf{0.7023} & \textbf{0.6427} \\
 & item\,+\,user, \texttt{fusion\_train} & \textbf{0.9413} & \textbf{0.8695} & \textbf{0.8972} & \textbf{0.8034} & \textbf{0.7772} & \textbf{0.6795} \\
 & item\,+\,user\,+\,contrastive & \textbf{\underline{0.9419}} & \textbf{0.8703} & \textbf{0.8993} & \textbf{0.8079} & \textbf{0.7732} & \textbf{0.6703} \\
\bottomrule
\end{tabular}
\end{table*}

\section{Embedding variants}
\label{app:image-routes}
\label{app:source-comparison}

Table~\ref{tab:image-routes} compares the text-only document against four
ways of adding the item image, for item-side \texttt{fusion\_train}.
Tables~\ref{tab:source-comparison-movie}--\ref{tab:source-comparison-music}
give AUC for every configuration under three embedding sources: the
text\,+\,visual document used throughout, the same document without its
visual line, and \texttt{gemini-embedding-2}, which reads the image directly
and also replaces the embedding model.

\begin{table}[H]
\caption{Ways of adding the image to the text document: AUC of item-side
\texttt{fusion\_train}. \emph{In document}: the
vision--language description inside the text document, as used throughout;
\emph{sum} and \emph{gate}: the same description embedded on its own and
added to the text vector, at full weight or through a learned gate;
\emph{multimodal}: \texttt{gemini-embedding-2}, which reads the image
directly (and also replaces the embedding model).}
\label{tab:image-routes}
\centering
\footnotesize
\setlength{\tabcolsep}{3pt}
\begin{tabular}{@{}llrrrrr@{}}
\toprule
& & \multicolumn{1}{c}{Text} & \multicolumn{4}{c}{Text\,+\,image} \\
\cmidrule(lr){4-7}
& & only & In doc. & Sum & Gate & Multim. \\
\midrule
\multirow{3}{*}{MCCLK}
 & Movie & 0.9392 & 0.9386 & 0.9378 & 0.9391 & 0.9394 \\
 & Music & 0.9222 & 0.9201 & 0.9202 & 0.9213 & 0.9210 \\
 & Book  & 0.7903 & 0.7947 & 0.7885 & 0.7737 & 0.7790 \\
\midrule
\multirow{3}{*}{LightGCN}
 & Movie & 0.9406 & 0.9414 & 0.9402 & 0.9411 & 0.9411 \\
 & Music & 0.9036 & 0.9010 & 0.9021 & 0.8996 & 0.9021 \\
 & Book  & 0.7589 & 0.7601 & 0.7671 & 0.7607 & 0.7341 \\
\bottomrule
\end{tabular}
\end{table}
\begin{table}[H]
\caption{Movie: AUC of every configuration under the three embedding sources of Appendix~\ref{app:source-comparison}; columns as in Table~\ref{tab:image-routes}. Reading: the three sources agree to within $0.0041$ AUC in every row (median $0.0008$), so on Movie the source is immaterial.}
\label{tab:source-comparison-movie}
\centering
\footnotesize
\setlength{\tabcolsep}{3pt}
\begin{tabular}{@{}llrrr@{}}
\toprule
& Config. & Text only & In doc. & Multim. \\
\midrule
\multirow{7}{*}{MCCLK}
 & item, \texttt{fusion\_post} & 0.9356 & 0.9352 & 0.9360 \\
 & item, \texttt{fusion\_train} & 0.9392 & 0.9386 & 0.9394 \\
 & user, \texttt{fusion\_post} & 0.9367 & 0.9363 & 0.9363 \\
 & user, \texttt{fusion\_train} & 0.9403 & 0.9402 & 0.9403 \\
 & LLM as contrastive view & 0.9378 & 0.9378 & 0.9376 \\
 & item\,+\,user, \texttt{fusion\_train} & 0.9441 & 0.9406 & 0.9444 \\
 & item\,+\,user\,+\,contrastive & 0.9440 & 0.9403 & 0.9444 \\
\midrule
\multirow{7}{*}{LightGCN}
 & item, \texttt{fusion\_post} & 0.9353 & 0.9352 & 0.9356 \\
 & item, \texttt{fusion\_train} & 0.9406 & 0.9414 & 0.9411 \\
 & user, \texttt{fusion\_post} & 0.9380 & 0.9378 & 0.9371 \\
 & user, \texttt{fusion\_train} & 0.9392 & 0.9386 & 0.9404 \\
 & LLM as contrastive view & 0.9390 & 0.9392 & 0.9391 \\
 & item\,+\,user, \texttt{fusion\_train} & 0.9395 & 0.9413 & 0.9389 \\
 & item\,+\,user\,+\,contrastive & 0.9398 & 0.9419 & 0.9378 \\
\bottomrule
\end{tabular}
\end{table}

\begin{table}[H]
\caption{Book: AUC of every configuration under the three embedding sources of Appendix~\ref{app:source-comparison}; columns as in Table~\ref{tab:image-routes}. Reading: the sources agree to within $0.005$ in half of the rows (median spread $0.0050$) and diverge most on LightGCN, up to $0.0333$ for user-side fusion.}
\label{tab:source-comparison-book}
\centering
\footnotesize
\setlength{\tabcolsep}{3pt}
\begin{tabular}{@{}llrrr@{}}
\toprule
& Config. & Text only & In doc. & Multim. \\
\midrule
\multirow{7}{*}{MCCLK}
 & item, \texttt{fusion\_post} & 0.7783 & 0.7795 & 0.7815 \\
 & item, \texttt{fusion\_train} & 0.7903 & 0.7947 & 0.7790 \\
 & user, \texttt{fusion\_post} & 0.7696 & 0.7693 & 0.7660 \\
 & user, \texttt{fusion\_train} & 0.7892 & 0.7934 & 0.7942 \\
 & LLM as contrastive view & 0.7661 & 0.7657 & 0.7672 \\
 & item\,+\,user, \texttt{fusion\_train} & 0.8094 & 0.8071 & 0.8028 \\
 & item\,+\,user\,+\,contrastive & 0.8105 & 0.8086 & 0.8059 \\
\midrule
\multirow{7}{*}{LightGCN}
 & item, \texttt{fusion\_post} & 0.7851 & 0.7880 & 0.7836 \\
 & item, \texttt{fusion\_train} & 0.7589 & 0.7601 & 0.7341 \\
 & user, \texttt{fusion\_post} & 0.7499 & 0.7487 & 0.7507 \\
 & user, \texttt{fusion\_train} & 0.7414 & 0.7335 & 0.7081 \\
 & LLM as contrastive view & 0.7026 & 0.7023 & 0.7032 \\
 & item\,+\,user, \texttt{fusion\_train} & 0.7452 & 0.7772 & 0.7441 \\
 & item\,+\,user\,+\,contrastive & 0.7690 & 0.7732 & 0.7439 \\
\bottomrule
\end{tabular}
\end{table}

\begin{table}[H]
\caption{Music: AUC of every configuration under the three embedding sources of Appendix~\ref{app:source-comparison}; columns as in Table~\ref{tab:image-routes}. Reading: the median spread across sources is $0.0047$; the largest, $0.0488$, is LightGCN with item and user fusion, where the multimodal embedding is lowest.}
\label{tab:source-comparison-music}
\centering
\footnotesize
\setlength{\tabcolsep}{3pt}
\begin{tabular}{@{}llrrr@{}}
\toprule
& Config. & Text only & In doc. & Multim. \\
\midrule
\multirow{7}{*}{MCCLK}
 & item, \texttt{fusion\_post} & 0.9090 & 0.9073 & 0.9050 \\
 & item, \texttt{fusion\_train} & 0.9222 & 0.9201 & 0.9210 \\
 & user, \texttt{fusion\_post} & 0.8480 & 0.8452 & 0.8433 \\
 & user, \texttt{fusion\_train} & 0.8713 & 0.8678 & 0.8723 \\
 & LLM as contrastive view & 0.8674 & 0.8673 & 0.8692 \\
 & item\,+\,user, \texttt{fusion\_train} & 0.9277 & 0.9192 & 0.9290 \\
 & item\,+\,user\,+\,contrastive & 0.9279 & 0.9202 & 0.9294 \\
\midrule
\multirow{7}{*}{LightGCN}
 & item, \texttt{fusion\_post} & 0.8970 & 0.8922 & 0.8640 \\
 & item, \texttt{fusion\_train} & 0.9036 & 0.9010 & 0.9021 \\
 & user, \texttt{fusion\_post} & 0.8224 & 0.8221 & 0.8208 \\
 & user, \texttt{fusion\_train} & 0.8629 & 0.8607 & 0.8562 \\
 & LLM as contrastive view & 0.8406 & 0.8409 & 0.8408 \\
 & item\,+\,user, \texttt{fusion\_train} & 0.9036 & 0.8972 & 0.8548 \\
 & item\,+\,user\,+\,contrastive & 0.9041 & 0.8993 & 0.8654 \\
\bottomrule
\end{tabular}
\end{table}

\section{Hyperparameters}
\label{app:hparams}

Embedding size is $64$, batch size $2048$, learning rate $3\times10^{-3}$,
$L_2$ weight $10^{-5}$, node dropout $0.5$, message dropout $0.1$, and
knowledge-graph propagation uses $2$ hops. Aggregation depths follow Table~1
of~\cite{mcclk}: collaborative depth $K$ is $2$ on movie and book and $3$ on
music, also used by LightGCN; semantic depth $L$ is $1$ and $2$ respectively;
structural depth is $2$. Contrastive weights keep their released values,
$\gamma$ in Eq.~\eqref{eq:view} is $1$, and $\tau$ in Eq.~\eqref{eq:gate} is
taken from $\{2,5\}$.

\section{Vision--language prompt}
\label{app:prompts}

Each item image was described by \texttt{gemini-2.5-flash}~\cite{gemini25};
the description becomes the visual line of the item's document. The prompt
for book covers is reproduced below; the film and artist prompts follow the
same pattern for their own kind of image.

\paragraph{Book covers.}
\begin{quote}\footnotesize
You are analyzing the front cover of a book for a recommendation-system knowledge graph. A book cover is a designed marketing object: its imagery, typography and color signal genre, theme and tone to a browsing reader before they read any text. Describe what a reader would perceive from the cover alone.

Rules: describe only what is visually observable in the design. Do not use outside knowledge of the book, its author, plot, or actual genre, even if you recognize the title. If people are depicted, describe styling and composition only, never the identity, age, ethnicity, or other demographic attributes of the figures. For each visual cue you name, also name the genre/theme association a reader would draw from it, grounded in the visible element.

Answer these four axes. Keep it SHORT and plain: exactly one sentence each for axes 1-3, at most two sentences for axis 4. No long paragraphs.

1. \textbf{visual\_style}: the medium and design language (photographic, illustrated, graphic/vector, typographic-only, minimalist, ornate, collage, glossy mass-market, etc.), the title typography in brief, and any era feel (modern digital gloss, mid-century, classic series livery, retro).

2. \textbf{theme\_imagery}: the main depicted subject or motif and the theme or subject-matter association it suggests (e.g. lone figure in a landscape $\rightarrow$ introspective/literary; weapon or running figure $\rightarrow$ crime/thriller; castle or dragon $\rightarrow$ fantasy; embracing couple $\rightarrow$ romance; soft-focus domestic scene $\rightarrow$ book-club fiction; bright cartoon $\rightarrow$ children's).

3. \textbf{mood}: the emotional tone the cover projects (ominous, cozy, romantic, urgent, whimsical, austere, nostalgic) and the color palette or visual elements that produce it.

4. \textbf{reader\_impression}: in at most two sentences, what a reader seeing only this cover would expect about the book's genre, tone and audience --- phrased as ``a reader might expect / associate this with X'', not as fact about the book.

If the image is unreadable, a placeholder, or clearly not a book cover, set all four values to the single word ``unusable''.

Output a single JSON object with keys: visual\_style, theme\_imagery, mood, reader\_impression.
\end{quote}

\end{document}